# Group-based WSN with the use of LoRa for long-range communications

José Luis García-Navas
*Universitat Politècnica de València, Spain*
jogarna3@teleco.upv.es

Laura García
*Universitat Politècnica de València, Spain*
laugarg2@teleco.upv.es

Jaime Lloret
*Universitat Politècnica de València, Spain*
jlloret@dcom.upv.es

Oscar Romero
*Universitat Politècnica de València, Spain*
oromero@dcom.upv.es

Pascal Lorenz
*University of Haute Alsace, Colmar, France*
lorenz@ieee.org

***Abstract—Wireless Sensor Networks (WSNs) are widely*** **spread to monitor all type of parameters with the aim of improving our every-day lives. Typical WSN are networks on which only one wireless technology is used, so applicability and restrictions are determined by it. In this paper, a WSN of WSNs with the configuration of multiple wireless technologies is proposed. A network discovery system is defined to explain how to build the topology of a network with different standards. In the same way, a routing protocol is defined to communicate devices with different wireless technologies. As part of the network, LoRa technology is intended to cover long distances so it can be used to interconnect WSNs located on the edge to the Core of the network. Low-cost Heltec LoRa WiFi v2 devices are employed to determine the performance of low-cost solutions for one hop. This study is done for both 433 MHz and 868 MHz devices, which are the available frequencies in Europe. The results show that the best coverage results are obtained for SF 7 in all cases. Furthermore, the use of these low-cost devices is not advised for distances above 1 Km.**

## I. INTRODUCTION

The use of Wireless Sensor Network (WSN) is widely spread today because of their multiple possible utilities and the number of different options, devices, and configurations they admit. WSNs can be used for multiple purposes, such as health monitoring, environmental monitoring, military and security applications, industrial security, home automation, car theft control, monitoring in agriculture, sports applications, among others [1]. Some research focused on detecting the existence of traffic near any circle or intersection and then route it based on density [2], or monitoring crops and the irrigation system, or the evaluation of the risk of fire and early detection of forest fires [3]. To carry out the transmission of the collected information, wireless technologies such as Bluetooth, Zigbee, Wi-Fi, or LoRa are used.

All WSN applications shown in recent research share the fact that only one wireless technology is used throughout the network and therefore they do not combine different wireless technologies at the same time. In addition, another fundamental part of WSNs is the utilized network discovery and routing protocol, since this can influence the efficiency of the network, energy consumption, or latency. Both protocols will depend on the employed wireless technology.

Existing investigations are focused on developing or improving network discovery and routing protocols. Some of them illustrated the existing routing protocol, such as Directed Diffusion and SPIN for WSN using data centric approach and present performance analysis of these protocols [4], some other presented new architectures and communication protocols to be scalable and tolerant to failures, to interconnect sensors and networks that provide services to smart cities [5]. The case of large-scale wireless Ad Hoc sensor network was studied in [6]. In the same way, investigations about network discovery protocols are carried out, such as [7] on which Kohvakka et al. presented an energy-efficient neighbour discovery protocol targeted at synchronized low duty-cycle medium access control (MAC) schemes such as IEEE 802.15.4 and S-MAC. With their proposal they were able to decrease the need for costly network scans. Another example is the study of Wei et al. [8] who proposed a novel deterministic neighbour discovery method, called Lightning, thought to reduce energy consumption.

Researchers have investigated and worked in-depth on different topics related to WSNs, network architectures, and protocols. But recent articles study these topics separately, so the number of papers in which all topics are addressed at the same time is much smaller. An example of recent investigations combining two different technologies is [9] on which authors presented a scalable MAC framework assisted by machine learning for the Heterogeneous IoT system, called MML. IoT devices coexist with the WiFi users in the unlicensed ISM spectrum. MML enables the gateway to predict the number of WiFi users and IoT devices to dynamically adjust the MAC frame length and achieve a stable throughput performance. Furthermore, there is no investigation about combining multiple wireless technologies that operate together, employing a specific network discovery and routing protocol. Therefore, it is a wide area of knowledge to research.

Designing and developing a network architecture, network discovery protocol, and routing protocol is a difficult task, that needs considerable background work obtaining data on the technologies used on the network. This data will help to know how technologies perform and which are the necessities of the network. Testing wireless technologies is another wide research topic on which a big number of researchers focus their studies. LoRa is a technology whose use allows the design of low-cost systems to monitor and control from long distances. For that reason, some researchers tested LoRa characteristics, evaluating the LoRa coverage within the Dakar peninsula covering a ground area of 83Km2. The measurements were carried out in the ISM frequency of 868MHz and using 14dBm transmit power with a spreading factor of 12 [10]. Furthermore, some other authors studied and compared the actual coverage area of the LoRa network in both the indoor and outdoor condition. Their results showed in [11] that the quality of LoRa network is determined not only by the distance from the gateway, but also by the effect of path loss caused by structural elements.

In this paper, a group-based WSN with multiple wireless technologies is proposed. Furthermore, as it is intended to interconnect multiple WSNs that will likely be separated by long distances due to their different end purposes, LoRa technology is well suited to be configured as Core technology to interconnect them. Therefore, the performance of low-cost LoRa devices with different configurations is evaluated for possible uses. The proposal consists of defining the main characteristics of the network, and how the discovery network protocol and the routing protocol will perform to enable multiple possibilities and functionalities for wireless communication. As part of the study of the wireless technologies applied on the network, in this paper, we analyze the performance of LoRa utilizing low-cost devices using different frequency bands and SF configurations.

The rest of the paper is structured as follows. Section II presents the related work. The proposal of the network and the network discovery and routing protocol are detailed in Section III. Section IV describes the testbed. Results are discussed in Section V. Finally, Section VI describes the conclusion and future work.

## II. RELATED WORK

This section presents different works related to the design of network architectures, the network discovery and routing protocols, and LoRa performance tests for WSN.

As one of the main aspects to think about and design when configuring a network, the architecture of the network will vary depending on the intended use of the network, the applied technology, and the devices that make up the network. In [12] Kuo et al. presented a WSN-based IoT platform for wide-area and heterogeneous sensing applications. Their WSN is based on the IEEE 802.15.4e time slotted channel hopping (TSCH) protocol because of its benefits, such as multi-hop transmission, collision-free transmission, and high energy efficiency. They also presented a new synchronization scheme and a burst transmission feature to boost the network capacity and reduce energy waste. Finally, they proposed a new scheme to compensate the clock drift for every timeslot and improve the performance of time synchronization. Others, such as Khan et al. in [13] reviewed the state of the art and proposed a novel architecture for WSN virtualization. Their proposal has four layers (physical, virtual sensor, virtual sensor access, and overlay layer) and relies on a Constrained Application Protocol (CoAP). They illustrated its potential by using it in a scenario where a single WSN is shared by multiple applications, one of which is a fire monitoring application. They concluded that both WSN node-level virtualization and existing WSN standard specifications are still in their infancy. Finally, Aponte-Luis et al. in [14] presented an original approach regarding the design of an efficient WSN for industrial monitoring and control in terms of power consumption, data availability, authenticity, confidentiality, and friendly and easy remote configuration.

Once the network topology is configured, it is necessary to design a protocol to allow the devices to know this architecture and the other devices they can communicate with. Some recent papers are focused on developing new and better topology discovery protocols. Gaglio et al. in [15] proposed a distributed lightweight implementation of network discovery for simple IoT devices. Interoperability in network discovery is addressed from a thing-centric perspective by the exchange of executable and symbolic code directly among devices with limited resources. The symbolic code, which allows to be changed at runtime, is included as a network packet payload, and is exchanged among different devices. That way, all nodes, both resource-rich and resource-constrained IoT devices, can construct the network topology graph incrementally and without any a priori information. Kipongo et al. in [16] discussed the possibility of how to increase the efficiency and reduce the control traffic overhead through Topology Discovery (TD) in Software Defined WSN (SDWSN). They reviewed the currently existing standard OFDP as the key protocol for discovering the underlying network topology for SDWSN TD. Furthermore, they investigated some of the open research issues based on TD by incorporating SDN in WSN, resulting in moderate control traffic overhead so that the sensor network is not overloaded.

Both network discovery protocol and routing protocol are essential for the performance of a network. The network discovery protocol allows devices to find each other, and the routing protocol allows communication between them. The routing protocol is another main topic of research. Singh et al. in [17] proposed an energy-efficient cross-layer-based adaptive threshold routing protocol for WSN. In this protocol, a combination of the proactive and reactive network is considered for effective data transmission. The authors proved that this method is very effective for the construction of WSNs for optimized energy consumptions. Their results show more stability and prolonged network lifespan when compared to some other clustering algorithms such as Distributive Energy-Efficient Clustering (DEEC), Energy-Efficient Heterogeneous Clustering (EEHC), and Enhanced Developed Distributive Energy-Efficient Clustering (EDDEEC). Messaoudi et al. in [18] presented a routing protocol for wireless sensor networks using a Cross-layer approach and leveraging fuzzy logic to optimize energy consumption. The protocol proposed checking the network status before making any routing decision. The authors proved that the Cross-layering technique is efficient to accomplish energy consumption optimizations.

The three aforementioned topics, architecture, network discovery, and routing protocol are designed depending on the technology that is going to be applied. In this case, our research is focused on LoRa technology. Therefore, other LoRa performance tests are reviewed. Nurgaliyev et al. in [19] carried out a study of energy consumption of transmitters based on LoRa technology using the LabView graphical development environment. They analyzed power consumption depending on the packet length, dependencies of system lifetime on sleep mode duration, and packet length. Astutik et al. in [20] focused their research on the performance evaluation of the integrated LoRa technology in WSN by testing the feasibility of its system performance. They considered two issues to be coped for communication system design such as wider coverage areas and the lower received signal strength. Their results showed a maximum distance of 200 m and a signal strength of -98 dBm. Existing investigations study these topics separately and are only focused on one applicability and technology. Our proposal is intended to be adaptive for multiple wireless technology combinations in the same network. For that reason, the architecture, network discovery, and routing protocol are based on that scenario. To design correctly all these aspects of the network, it is important to have real experiment data, in this paper, the performance of LoRa wireless technology with the use of low-cost devices for smart-city applications is analyzed and tested.

## III. PROPOSAL

The use of WSN to obtain data, monitor parameters, and exchange the acquired data, is widely spread. The wireless technology that enables communication within the network can be very diverse with the use of Wi-Fi, Bluetooth, LoRa, or Zigbee. The selection process will depend directly on the use of the network, the distance between devices, and other factors concerning the purpose and design of the network. All the technologies have both advantages and disadvantages that influence the system and network performance. Furthermore, the routing protocol affects the way information is exchanged. Selecting the correct wireless technology as well as the correct network discovery and routing protocol are some of the main decisions in the process of designing a network, that will limit the available utilities and functionalities.

The majority of WSNs only use one technology to communicate devices between them. Therefore, there are some initial restrictions that directly affect the applicability and possible uses of the network that cannot be solved. Each wireless technology is designed to be used in specific environments and conditions, therefore in some cases, no technology fits perfectly nor covers all the initial conditions of the network. For these reasons, we propose a WSN of WSNs with multiple wireless technologies, so every WSN can perform with a single wireless technology, different from the others, and communicate with other WSNs (different technology) at the same time. Considering that, devices of the global WSN will run one, two, or more wireless technologies, and that will depend on the transceivers incorporated in each device. So, some devices will be able to communicate using more than one wireless technology at the same time.

The proposed network includes next features:

- The global WSN is a combination of different WSNs interconnected between them, where multiple wireless technologies are configured.

- Every WSN performs with only one wireless technology: Wi-Fi, Bluetooth, LoRa, or Zigbee.

- All WSN contains at least two devices with two or more wireless technologies. These devices are the “Bridge devices” that interconnect different WSN.

- Apart from active “Bridge devices”, devices with multiple wireless technologies that are not active are intended to recover the network from failures.

- To consider the network as a single WSN of WSNs, a cross layer network discovery protocol and a cross layer routing protocol are proposed to be implemented. Fig. 1 shows an example of the network deployment. As it can be seen, there are devices that only use one technology whereas some others are able to use more than one technology. These devices are the “Bridge devices” between technologies. The network architecture is structured considering the requirements of each technology. Those “Bridge devices” are able to intercommunicate different WSN by processing packets of every wireless techonology to translate data from one packet format to another.

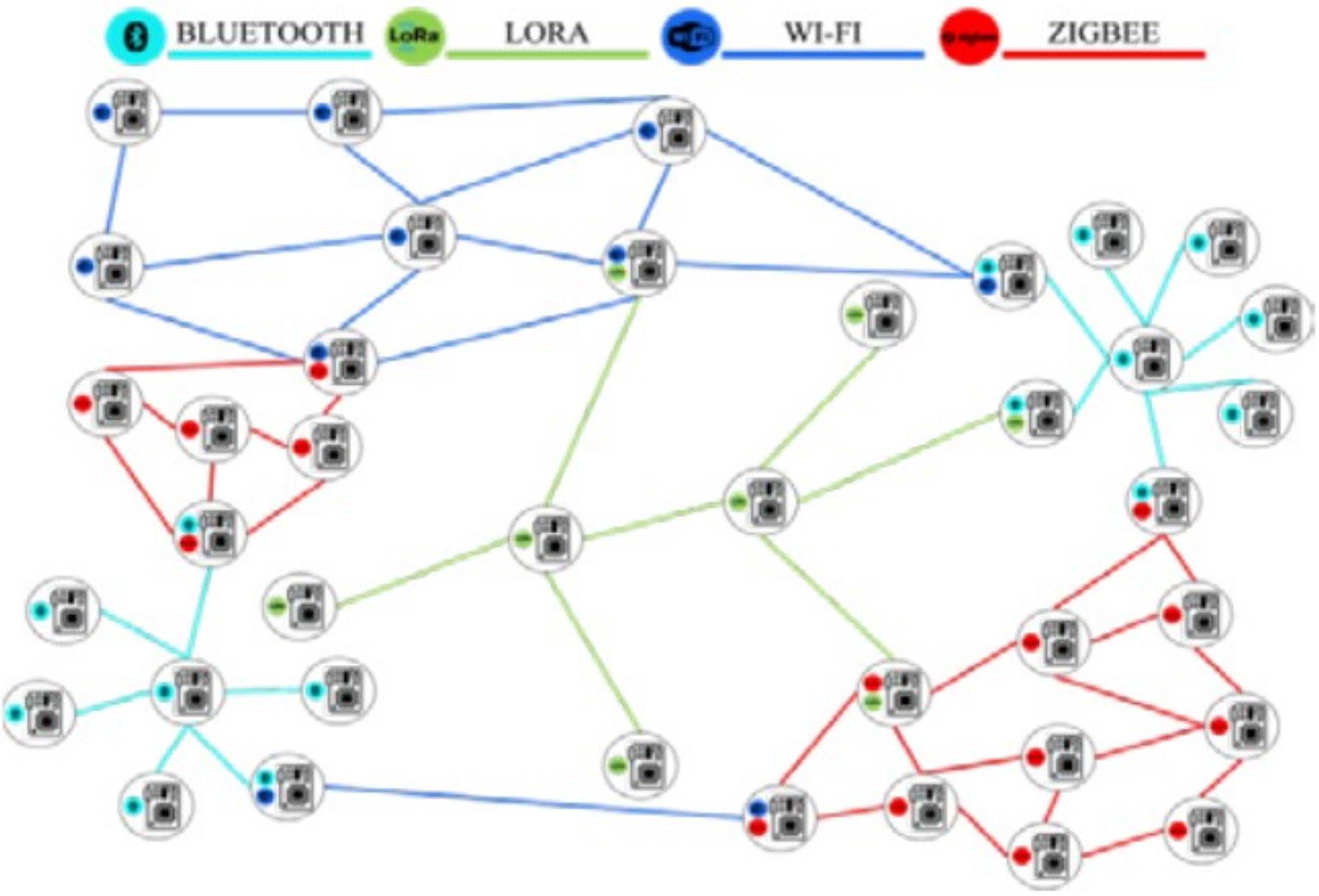

Fig. 1. Network of Wireless Sensor Networks.

Once the structure of the network has been defined and considering the characteristics that the network should have, network discovery protocol and routing protocol can be defined. These protocols are intended to communicate devices with the possibility of choosing the desired wireless technology and to translate data from one technology to another. Bluetooth, Zigbee and LoRa are technologies that use MAC protocol (Layer 2) to access and communicate between devices using frames, whereas Wi-Fi use IP protocol (Layer 3) to communicate using packets. For that reason, it is not possible to define a single protocol without applying cross layer techniques. Fig. 2 shows the protocol stack defined by OSI model on which layers 2 and 3 are highlighted. Network discovery and routing protocol of this proposal should be able to perform regardless the stack layer.

The network discovery protocol is mainly a layer 2 protocol that exchanges information between directly connected interfaces, sharing information about every own interface. Information exchanged contains technology available, device ID, address, among other information. This information is periodically updated, allowing devices to create a local information table on which they store possible output interfaces and technologies available. Thanks to this protocol it is possible to know devices connected to the network and build a network topology, to communicate with other devices regardless the technology.

The routing protocol, meanwhile, is a cross-layer design protocol that allows protocols belonging to different layers to collaborate and share network status information. That way, the proposed protocol benefits from existing protocols for wireless technologies and allows to exchange data between different wireless technologies. Routing protocol defines data exchange after knowing the topology and technologies used by devices. Fig. 3 shows how the protocol performs when a device receives an incoming packet. As it is described, the device will analyze if the wireless technology needed to forward the packet is the same as the incoming or not. In case of the existing difference between input and output technology, the protocol extracts all information needed from incoming packet and translates it to the output packet format, whatever wireless technology it is.

The routing protocol will define two different levels of devices: nodes and bridges. Node devices are those that even having the possibility of using more than one technology, only use one of them, whereas bridge devices are those that interconnect different WSN by using more than one technology. Additionally, bridge devices will control the routing control performance. Along the network must be sufficient devices capable of using more than one wireless technology, even if the play a node role, to recover the network from bridges failures. In this way, both the discovery and routing protocols are transparent to the technology and can be executed by all devices, so communication is possible through the entire network.

Having the possibility of choosing wireless technology to be used in the same global network, the advantages of all technologies can be exploited. This network configuration will allow benefiting from the low-cost performance and long-distance coverage that LoRa provides, the low-cost and low power consumption of Bluetooth, the high speed and bandwidth of WiFi, and the high number of ZigBee devices allowed in one network at the same time.

Due to the existing differences between wireless technologies, some parameters such as coverage, consumption, or operation frequencies, among others, should be studied separately for each other. These studies will allow understanding how every single technology works separately and will also help to derive possible uses in our proposal, combining the best main aspects of each wireless technology. The deployments of WSNs that utilize Bluetooth, WiFi, and ZigBee have been deeply analyzed. However, the performance of LoRa networks utilizing low-cost devices has still not been widely studied. For this reason, in this paper, LoRa technology is tested. One of the main advantages of LoRa technology is the long-distance coverage, so it can be utilized to be the technology to interconnect other WSN separated by long distances.

## IV. TESTBED DESCRIPTION

The methodology employed to perform the tests is described in this section.

LoRa is a technology known for its long-range coverage. However, that may not be the case for LoRa low-cost devices. For the performed tests, low-cost Heltec LoRa WiFi v2 [21] devices were employed to determine the coverage that low-cost solutions can obtain for one hop. This way, the network can be designed according to the experimental performance results. Both 433 MHz and 868 MHz devices were employed to test the frequencies that are available for use in Europe. These devices were tested with different low-cost antennas. Two antennas with a gain of 3 dBi and 5 dBi were tested for the 433 MHz frequency band and one antenna with a gain of 3 dBi was tested for the 868 MHz frequency band. Fig. 4 shows the form in which the measures were taken. The Received Signal Strength Indicator (RSSI) was measured at incremental distances. The antennas for the emitter and receiver were placed at the top of two cars that moved away from each other. The location of the tests is the avenue shown in Fig. 4, where there were no direct obstacles between the devices. The tests were repeated for each Spreading Factor (SF) configuration to assess the results for different LoRa settings.

On the other hand, the theoretical received power was calculated to compared it to the obtained results. In order to do so, (1) was utilized based on the model provided in [22].

$$P_{rx} = P_{tx-1m} + G_{rx} + G_{tx} - 32,4 - 20 \log_{10} f - 10 \times n \log_{10} d \tag{1}$$

For the link budget, the theoretical equation is presented in (2) as specified by [22].

$$Link_budget = \frac{P_{tx}}{S_r(BW,SF)} \tag{2}$$

Where $P_{tx}$ is the transmitted power, and $S_r$ is the receiver sensitivity, that depends on the bandwidth and the SF.

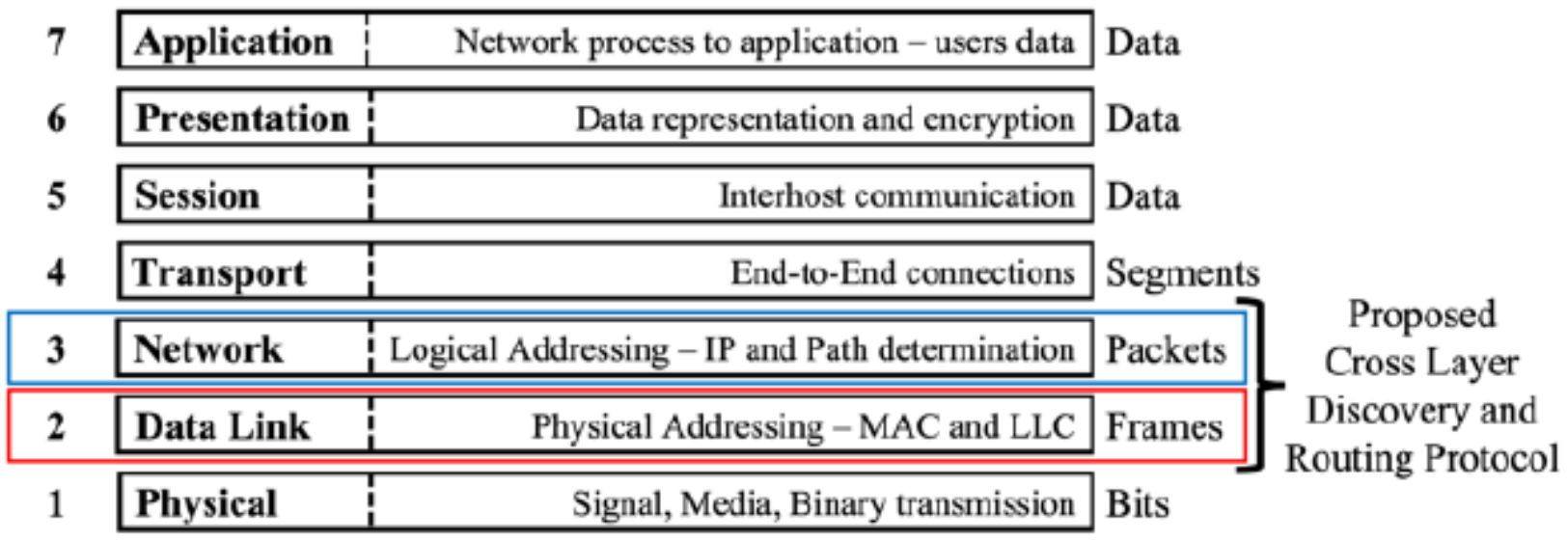

Fig. 2. Protocol Stack of the OSI model.

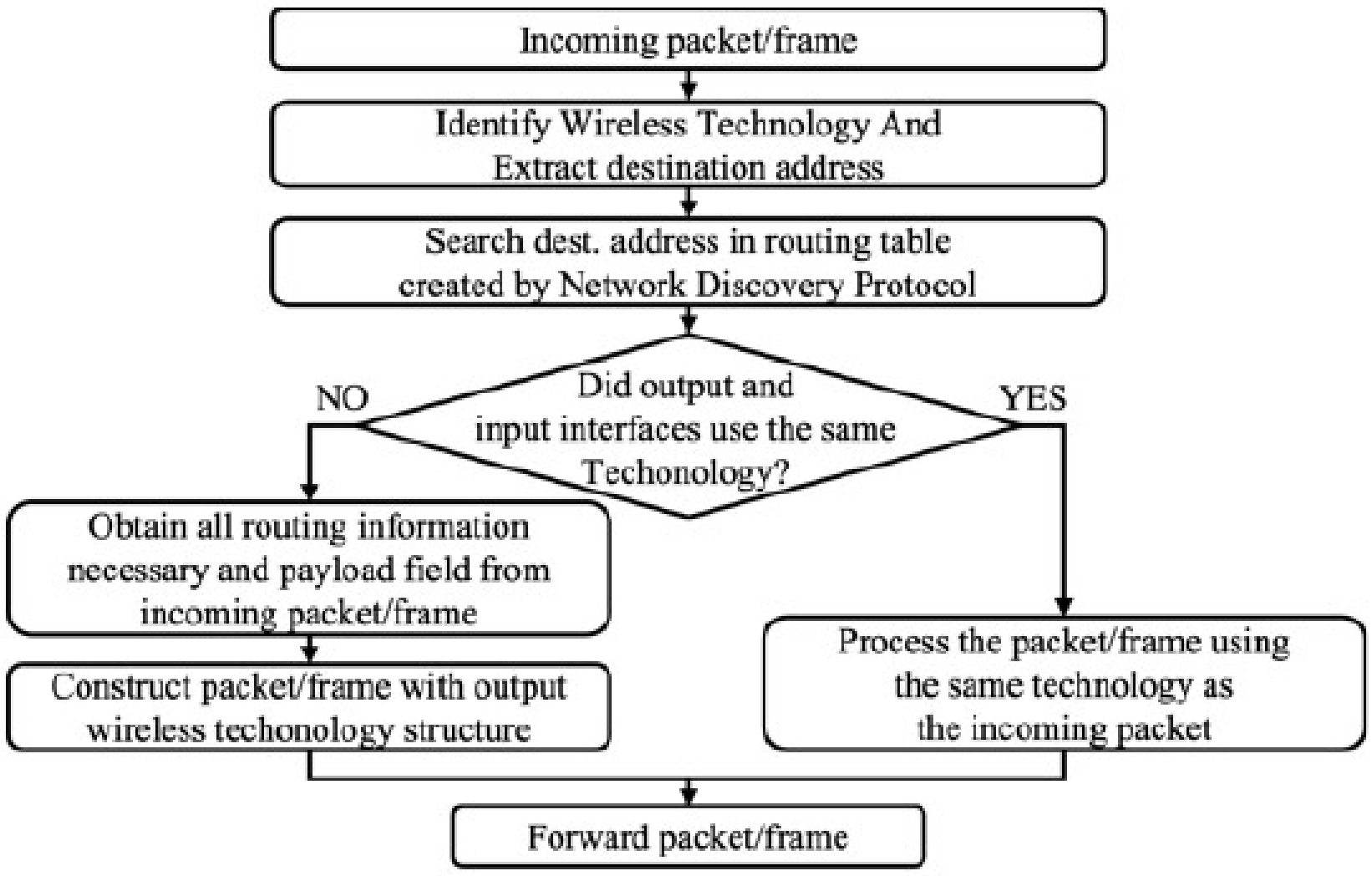

Fig. 3. Protocol frowarding process flow diagram.

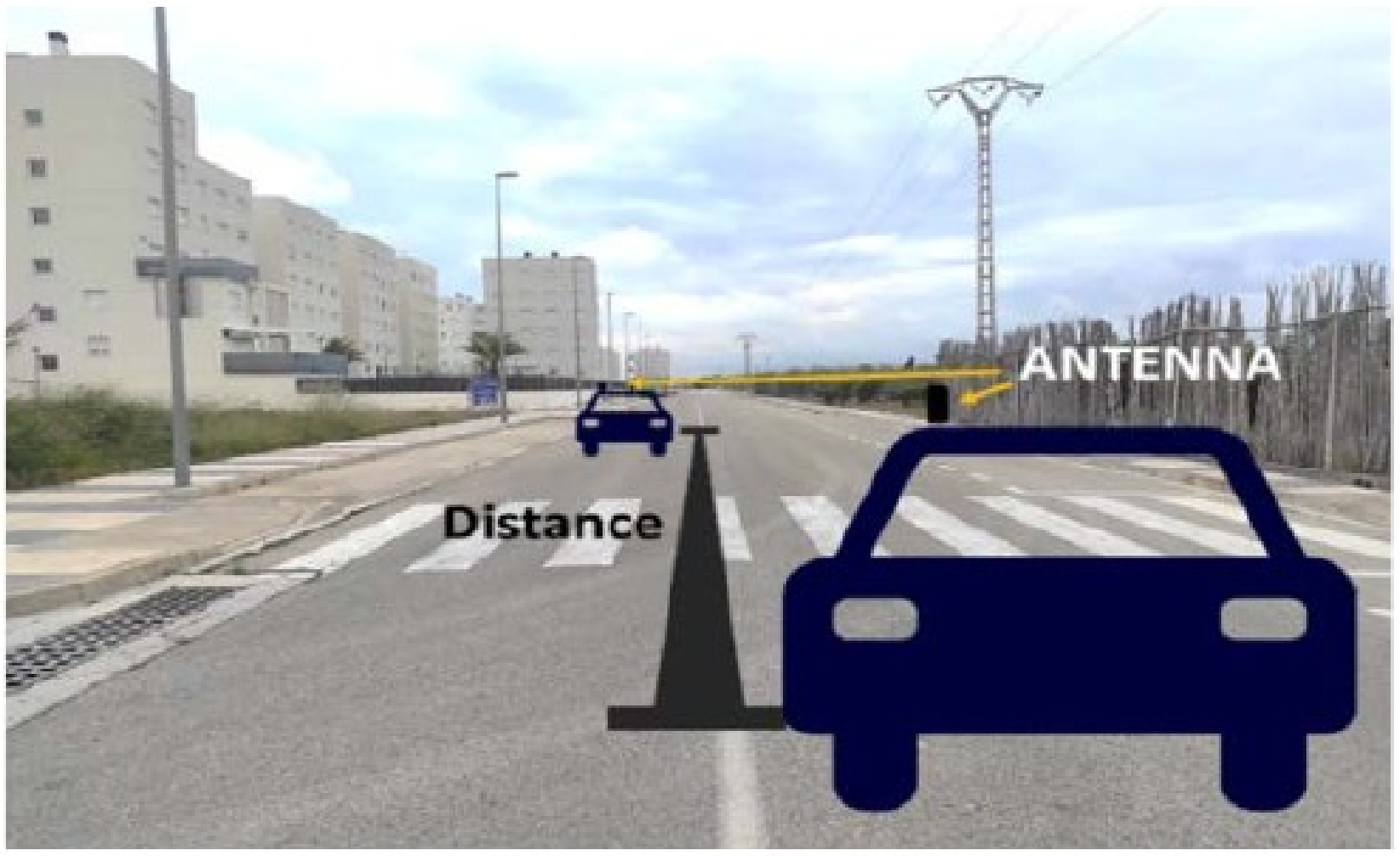

Fig. 4. LoRa testbed.

## V. RESULTS

In this section, the results for the tests described in the previous section are presented.

The results for SF 7 are presented in Fig. 5. As it can be seen, the best results for this SF are for the 433 MHz frequency band with the 3 dBi antenna. As it can be seen, the results are better than the theoretical received power. On the other hand, the case of 433 MHz and 5 dBi antenna gain obtained similar values to those of the theoretical ones up to distances of 600 m. approximately. The worst case is that of 868 MHz and an antenna with a gain of 3 dBi as it was expected as indicated by the theoretical results. However, the obtained results for the Heltec devices were significantly better than those of the theoretical values, which present evident differences between frequency bands.

The results for SF 8 are provided in Fig. 6. It can be seen that worse results were obtained with this SF for the 433 MHz frequency band compared to the previous SF configuration. In this case, the case with 433 MHz and an antenna gain of 5 dBi performed better than that of 433 MHz and an antenna gain of 3 dBi. Furthermore, the differences between the results for the configuration of 868 MHz and an antenna with a gain of 3 dBi were less prominent than in the previous case. The results for 433 MHz were very similar to those of the theoretical results up to 400 m. approximately.

Figure 7 presents the results for SF 9. The tests for the 433 MHz devices were similar for both antennas. Furthermore, these results were similar as well to those of the previous case. For the case of the tests performed with the 868 MHz frequency band, the difference with those obtained from the 433 MHz tests have a greater difference than that obtained in the previous case.

Figure 8 presents the results for SF 10. In this case, the best results are obtained by the tests performed with the devices working at the 433 MHz frequency band with the 5 dBi antenna gain. However, the results for both antennas at 433 MHz are similar. Lastly, there is greater difference between the results for 433 MHz and 868 MHz with this SF.

The results for SF 11 are presented in Figure 9. This SF presents the worst results for both the combination of 433 MHz with an antenna gain of 3 dBi, and 868 MHz with an antenna gain of 3 dBi. It can be also seen higher differences to the theoretical results for the case of 433 MHz with an antenna gain of 5dBi than those of the previous cases.

Lastly, the results for SF 12 are presented in Fig. 10. In all cases, the results for SF 12 are better than those of the previous case. Furthermore, although the best results are those for the 433 MHz device with the antenna having a gain of 3 dBi, there is a great similarity between the results for all cases. As in the previous case, there are some differences between the results obtained for the 433 MHz frequency band with the antenna gain of 5 dBi and the theoretical ones.

Comparing all the results, the RSSI values for the 433 MHz device with the 5 dBi antenna were overall worse than those with the 3 dBi antenna by 1.73%. However, there was a minimum improvement for SF 8 and SF 10. The results for the 868 MHz tests were worse than those of the 433 MHz and 3 dBi combination by 7.52%. However, SF8 presented the least difference. It is important to remark that the reason for using 868 MHz, even when shorter distances are achieved, is due to the possibility of sending more data than possible with 433 MHz. Lastly, the 868 MHz results are 5.72% worse than those of the configuration with 433 MHz and the antenna with the 5 dBi gain. The least differences were obtained for SF 12.

As it can be seen, differences in received power were obtained for all configurations. However, it is more difficult to obtain noticeable differences with low-cost devices than with high quality, more expensive devices. This is important when designing the implementation of a network of WSN, as the number of low-cost devices that are needed to send the data from one location to another is greater than that of high-end devices. Furthermore, multi-hop protocols for LoRa should be used to enable the communication for distances greater than 1 km if these low-cost devices are utilized.

## VI. CONCLUSION AND FUTURE WORK

In this paper a group-based WSN on which multiple to technologies has been proposed to solve traditional limitations and restrictions. The defined network discovery protocol allows devices to discover neighbours regardless the technology used, as well as the routing protocol which is a cross layer protocol that communicate devices translating data between packet’s formats, depending on technologies. As part of the network, LoRa technology which is intended to cover long distances has been studied to determine the performance of low-cost solutions for one hop. Low-cost Heltec LoRa WiFi v2 devices has been studied for both 433 MHz and 868 MHz devices. Considering different configuration of SF, the SF7 settings presented the best results. Moreover, the tested low-cost devices are not suitable for distances further than 1 Km.

As future work, we would like to test other wireless technologies involved in our proposal. Moreover, we would like to deeply describe the discovery and routing protocol, to finally implement and test entire topology.

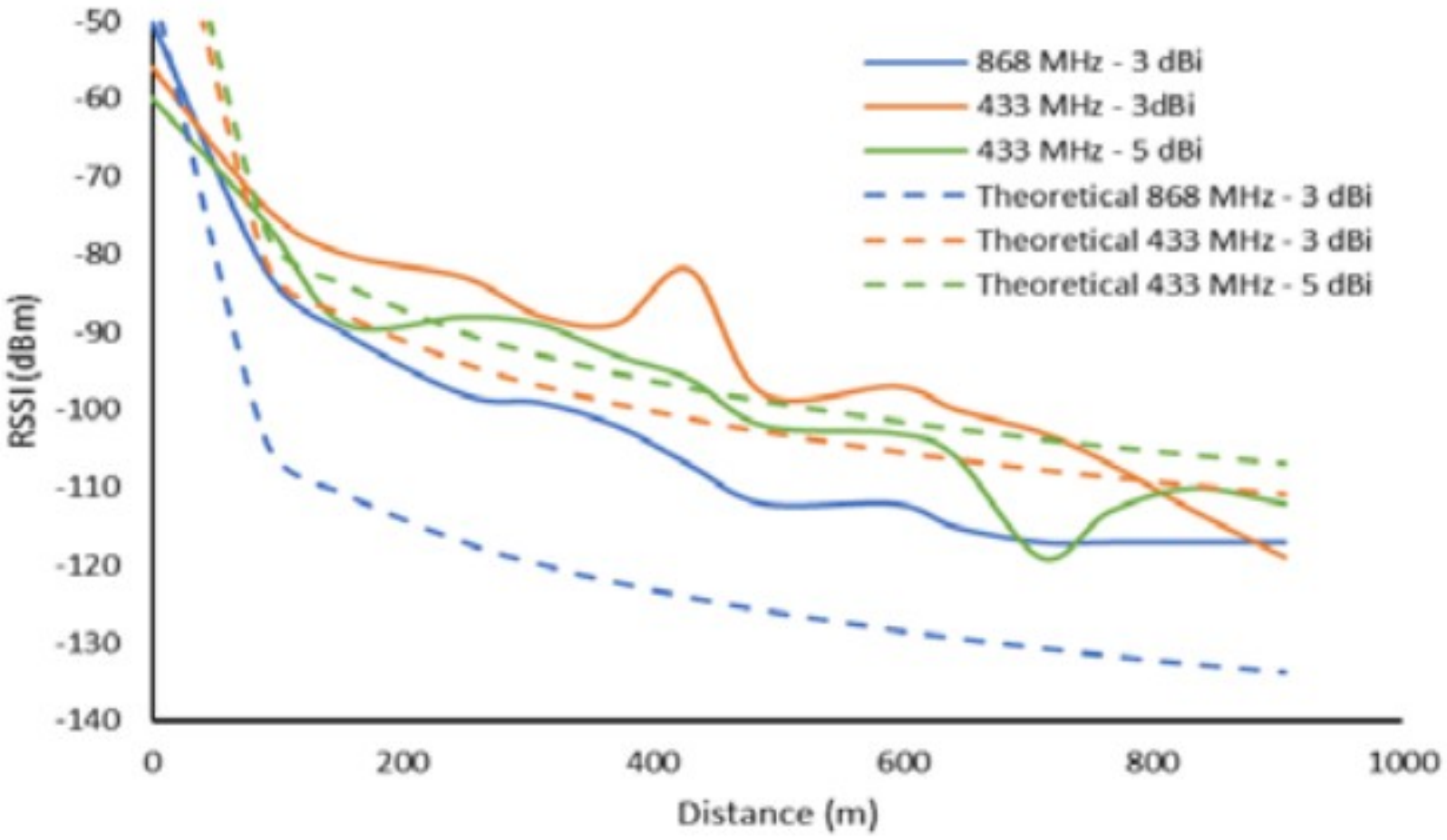

Fig. 5. Results for SF 7.

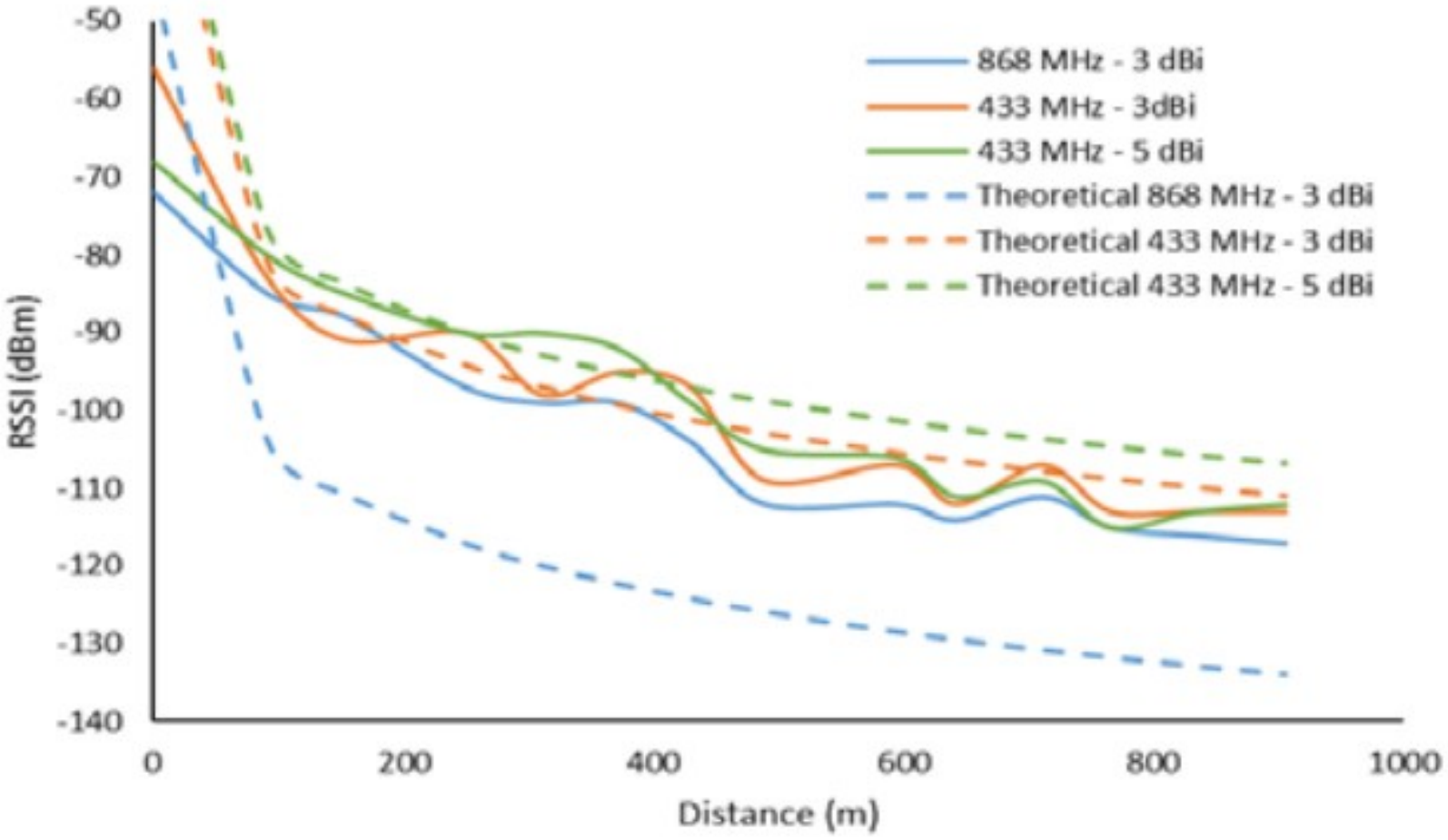

Fig. 6. Results for SF 8.

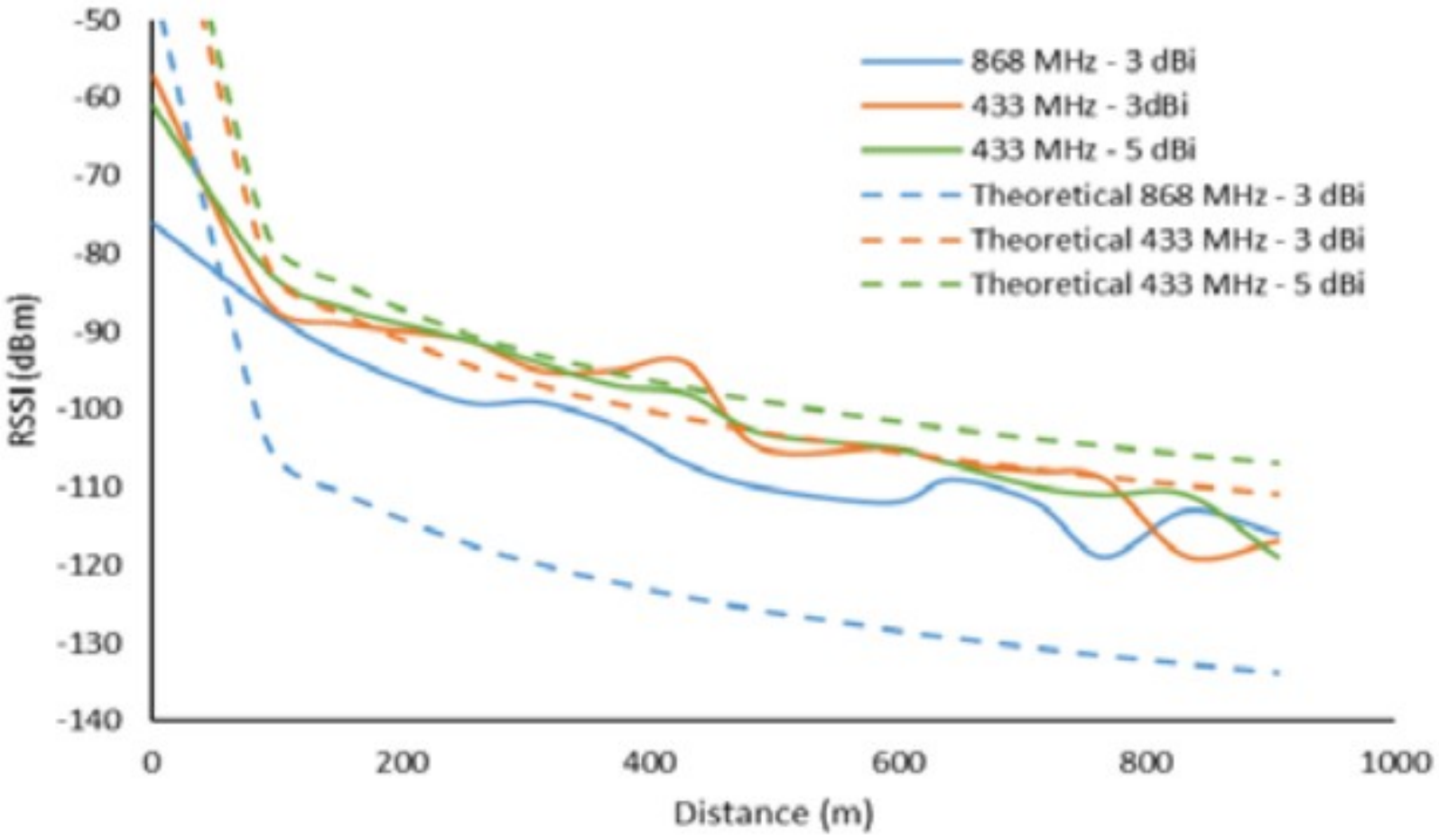

Fig. 7. Results for SF 9.

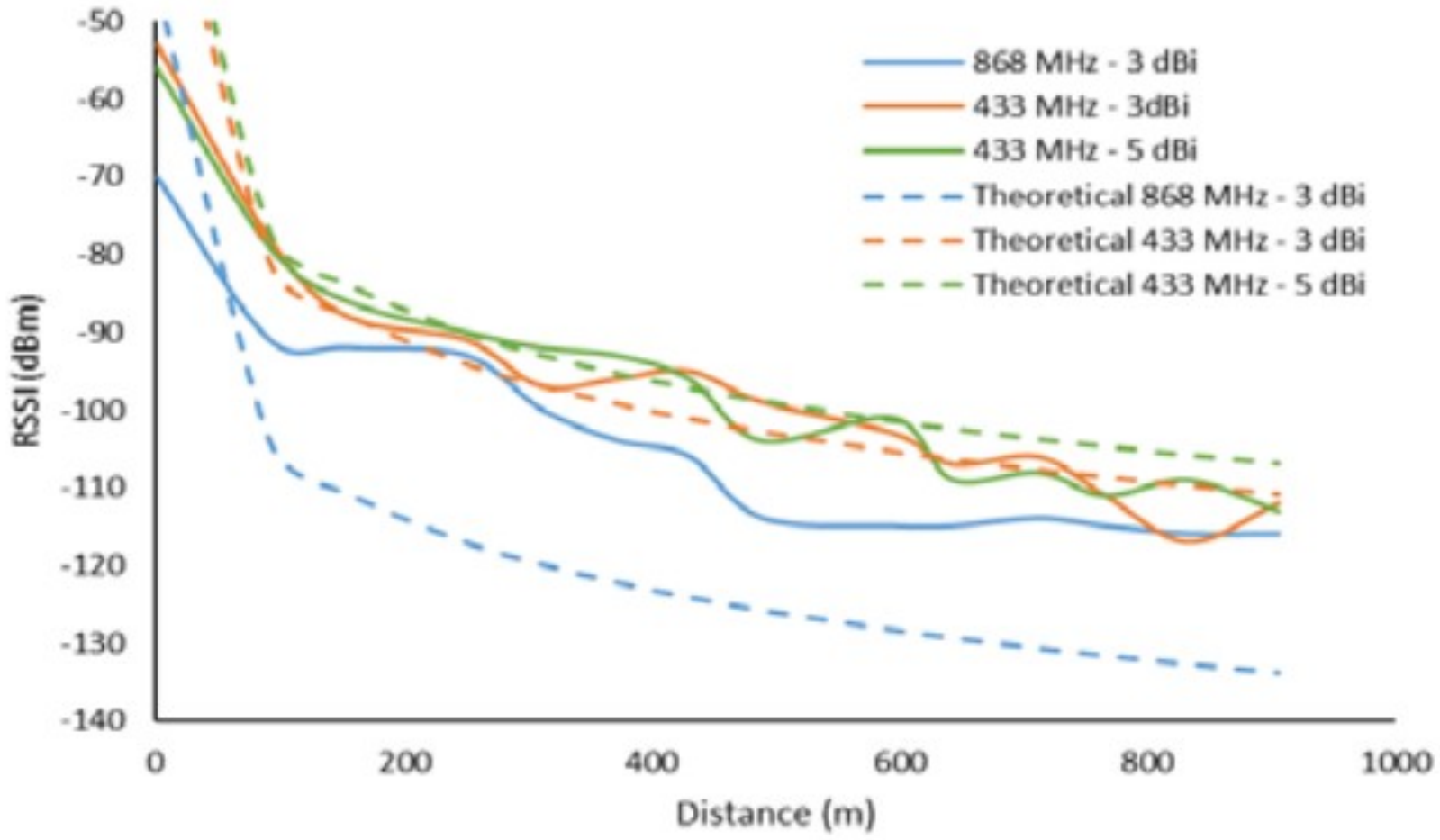

Fig. 8. Results for SF 10.

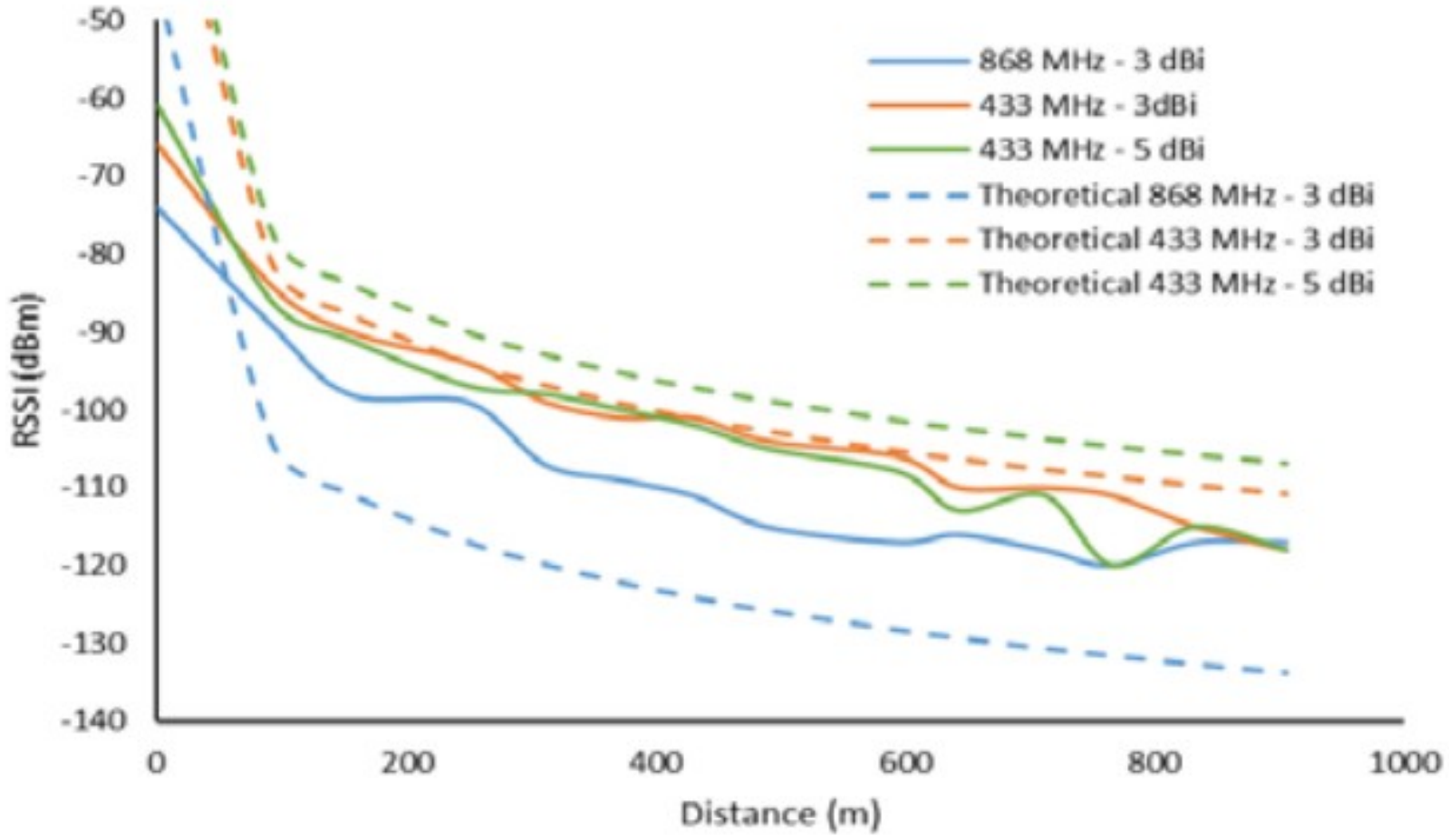

Fig. 9. Results for SF 11.

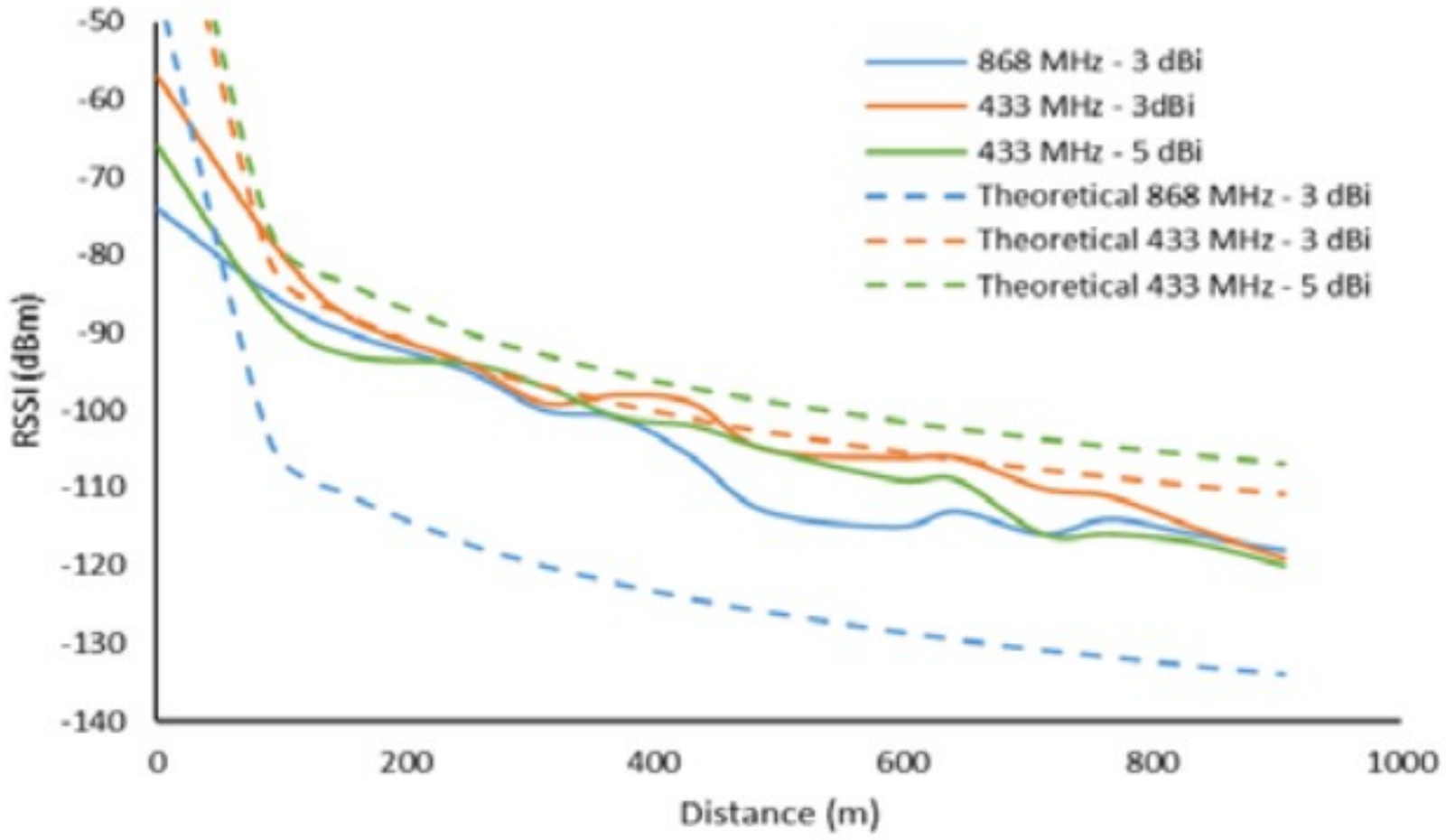

Fig. 10. Results for SF 12.

# ACKNOWLEDGMENT

This work has been partially supported by the “Ministerio de Educación, Cultura y Deporte”, through the “Ayudas para contratacion predoctoral de Formación del Profesorado Universitario FPU (Convocatoria 2019)”. Grant number FPU19/04023. This work has also been partially funded by the “Ministerio de Ciencia e Innovación” through the Project PID2020-114467RR-C33.